\documentclass{aa} 
 \usepackage[varg]{txfonts}
\usepackage{siunitx}
\usepackage{bbm}
\usepackage{fixmath}
\usepackage{graphicx}
\usepackage{caption}
\usepackage{subcaption}
\usepackage{booktabs}
\usepackage{multirow}
\usepackage[table]{xcolor}

\usepackage{siunitx}
\usepackage{natbib,twoopt}
\usepackage[hyphenbreaks]{breakurl}
\usepackage[breaklinks]{hyperref}
\bibpunct{(}{)}{;}{a}{}{,} 
\usepackage{orcidlink}
\usepackage{fancyvrb}          
\usepackage[normalem]{ulem}
\usepackage{xparse}

\usepackage{upquote} 
\usepackage{listings}
\usepackage{chngcntr}
\definecolor{cobalt}{rgb}{0.06, 0.2, 0.65}
\hypersetup{
  colorlinks,
  citecolor=cobalt,
  linkcolor=[rgb]{0.8, 0.2, 1.0},
  urlcolor=cobalt,
}
\makeatletter
  \newcommandtwoopt{\citeads}[3][][]{\href{http://adsabs.harvard.edu/abs/#3}%
    {\def\hyper@linkstart##1##2{}%
     \let\hyper@linkend\@empty\citealp[#1][#2]{#3}}}
  \newcommandtwoopt{\citepads}[3][][]{\href{http://adsabs.harvard.edu/abs/#3}%
    {\def\hyper@linkstart##1##2{}%
     \let\hyper@linkend\@empty\citep[#1][#2]{#3}}}
  \newcommandtwoopt{\citetads}[3][][]{\href{http://adsabs.harvard.edu/abs/#3}%
    {\def\hyper@linkstart##1##2{}%
     \let\hyper@linkend\@empty\citet[#1][#2]{#3}}}
  \newcommandtwoopt{\citeyearads}[3][][]%
    {\href{http://adsabs.harvard.edu/abs/#3}
    {\def\hyper@linkstart##1##2{}%
     \let\hyper@linkend\@empty\citeyear[#1][#2]{#3}}}
\makeatother

\def\gaia{\textit{Gaia}\xspace}
\def\gdr4{\textit{Gaia}~DR4\xspace}

\newcommand{\gdor}{$\gamma$~Dor\xspace}

\NewDocumentCommand{\add}{m g}{%
    \IfNoValueTF{#2} 
        {\textcolor{orange}{#1}} 
        {\textcolor{orange}{\sout{#1} #2}} 
} 

\NewDocumentCommand{\ok}{m g}{%
    \IfNoValueTF{#2} {#1} {#2} 
}

\NewDocumentCommand{\nok}{m g}{%
    \IfNoValueTF{#2} {#1} {\sout{#1} #2} 
}

\begin{document} 
\counterwithin{lstlisting}{section} 
\title{Recovering the missing $\gamma$ Doradus stars in \gaia Data Release 4}
\titlerunning{Recovering the missing \gdor stars in \gdr4}
\authorrunning{Huijse et al.}

\author{
P. Huijse\orcidlink{0000-0003-3541-1697}\inst{1}
\and
M. Kliapets\orcidlink{}\inst{1}
\and
J. De Ridder\orcidlink{0000-0001-6726-2863}\inst{1}
\and
D. J. Fritzewski\orcidlink{0000-0002-2275-3877}\inst{1}
\and
N. Chornay\orcidlink{0000-0002-8767-3907}\inst{2}
\and
L. Eyer\orcidlink{0000-0002-0182-8040}\inst{2}
\and
C. Aerts\orcidlink{0000-0003-1822-7126}\inst{1,3,4}
}
\institute{
Institute of Astronomy, KU Leuven, Celestijnenlaan 200D, B-3001 Leuven, Belgium\\
\email{pablo.huijse@kuleuven.be}
\and
Department of Astronomy, University of Geneva, Chemin Pegasi 51, 1290 Versoix, Switzerland
\and
Department of Astrophysics, IMAPP, Radboud University Nĳmegen, PO Box 9010, 6500 GL Nĳmegen, The Netherlands
\and
Max Planck Institute for Astronomy, Königstuhl 17, 69117 Heidelberg, Germany
}

\date{Received ...; accepted ...}

\abstract
{The $\gamma$~Doradus (\gdor) stars pulsate in gravity modes that probe their near-core regions. \gaia Data Release~4 (DR4) publishes epoch photometry for all sources, but its supervised classification assigns the \gdor class to only 408 of them, and classifies most known \gdor stars as solar-like variables (SOLARLIKE) or not at all.}
{We aim to recover the \gdor stars missing from the DR4 classification using \gaia data alone.}
{We trained a gradient-boosted classifier on the DR4 latent representation, which summarises the \gaia time series and XP and RVS spectra, and on the dominant frequency of the $G$ time series, for 141\,121 sources in the \gdor region of the colour--magnitude diagram with a significant periodicity. TESS classifications of g-mode pulsators, rotational variables, and binaries provide the labels, and the score thresholds are set at a fixed false-positive rate on TESS rotators per magnitude bin. We validated the result with independently confirmed \gdor stars and TESS light curves.}
{Our main catalogue contains 22\,315 \gdor candidates, 16\,928 of them in a high-purity subsample; 85\% are new, mostly classified as SOLARLIKE or unclassified in DR4. Its completeness decreases from 83\% at $G<13$ to 44\% at $G=14$--15, with upper limits on the purity of 0.92--0.97. TESS light curves confirm the dominant \gaia frequency for about 80\% of the members, and about half of them are multiperiodic.}
{\gaia data alone separate \gdor stars from solar-like and rotational variables. Their misclassification in DR4 likely stems from biases in the training set of the DR4 supervised classification rather than from a limitation of the data. This catalogue is a valuable resource for follow-up studies, notably in gravito-inertial asteroseismology.}

\maketitle
\nolinenumbers

\section{Introduction} \label{sec:intro}

The $\gamma$~Doradus (\gdor) stars are main-sequence A- and F-type stars pulsating in gravity (g) modes with periods of about 0.3--5\,d. 
Their g~modes probe the near-core regions, which makes them key targets for measuring internal rotation and convective core masses of intermediate-mass stars \citep{Mombarg2019,GangLi2020} by using the method of asteroseismology \citep[][for a review]{Aerts2021}. 
The \gaia mission \citep{DR1-DPACP-18} is building a large sample of such stars: \gaia Data Release 3 (DR3) revealed thousands of g-mode pulsator candidates \citep{DR3-DPACP-79}. The stellar parameters of these DR3 \gdor stars are in agreement with the genuine class members discovered from the {\it Kepler\/} space telescope \citep{Aerts2023}. Moreover, most of the 
\gdor stars discovered from DR3 were confirmed with independent light curves from the Transiting Exoplanet Survey Satellite mission \citep[TESS,][]{2014SPIE.9143E..20R} by \citet{HeyAerts2024}. 

\gaia Data Release~4 \citep[\gdr4;][]{DR4-DPACP-297} extends the photometric time series to about 66 months, doubling the baseline available in DR3. For \gdor stars, whose amplitudes are often only a few mmag, the longer baseline and the larger number of epochs make the dominant frequency easier to detect and more precise. More importantly, DR4 publishes epoch photometry for all sources, whereas DR3 did so only for about 12 million variable sources. 
Its variability processing comprises a general variability detection step \citep[GVD;][]{DR4-DPACP-244}, a supervised classification \citep{DR4-DPACP-258}, an unsupervised representation learning \citep{DR4-DPACP-298}, and specific object studies of individual classes of variable sources \citep[see][for an overview]{DR4-DPACP-255}.

The supervised classification processed nearly 278 million sources and assigned a variability class to 27 million of them. 
Only 408 were classified as \gdor stars (GDOR), 208 of which are brighter than $G=15$ and lie mostly in the nominal \textit{Kepler} field \citep{Borucki2010}. Most known \gdor stars, including those confirmed with TESS, are instead classified as SOLARLIKE, a class intended for stars with variability due to magnetic activity, such as rotational modulation by spots and flares \citep{DR4-DPACP-258}, or left unclassified (Sect.~\ref{sec:refs}). 

In this paper we investigate the cause of the misclassification and recover the missing \gdor stars from the DR4 data. We train a dedicated classifier on the DR4 latent representation of \citet{DR4-DPACP-298}, using TESS classifications of g-mode pulsators and of their main contaminants, rotational variables and binaries, as labels. 
Because rotational variables overlap with \gdor stars in colour, luminosity, and
frequency, we set the selection thresholds at a fixed false-positive rate on TESS rotators. 
This yields a main catalogue of 22\,315 \gdor candidates and a high-purity subsample of 16\,928, most of them classified as SOLARLIKE or unclassified in DR4. 
We characterise the completeness and purity of the catalogue with TESS g-mode pulsators, independent literature \gdor stars, and TESS light curves. We offer our DR4 \gdor catalogue to the community for further scrutiny in terms of their astrophysical properties.

\section{Data and sample selection} \label{sec:data}

\subsection{Selection} \label{sec:selection}

Our parent sample consists of the 6\,472\,477 sources processed by the DR4 autoencoder for sources brighter than median $G=15$ \citep{DR4-DPACP-298}. This autoencoder was trained on the normalised \gaia time series and XP and RVS spectra, and provides an 18-dimensional latent representation of each source, with $1\sigma$ uncertainties.
It was applied to sources that GVD flagged as variable, that have primary photometry and more than 40 field-of-view (FoV) observations in $G$.

For these sources, we also retrieved the parallax $\varpi$, the $G_\mathrm{BP}-G_\mathrm{RP}$ colour, and two estimates of the extinction $A_G$ and reddening $E(G_\mathrm{BP}-G_\mathrm{RP})$ from the \gaia\ DR4 astrophysical parameters \citep{DR4-DPACP-237}: those of GSP-Phot \citep{DR3-DPACP-156} and, for the sources it processes, those of ESP-HS, the module designed for hot stars \citep{2024ees..conf...59F}.
They are available for 12\% of the initial selection defined below, and we used them to identify hot stars that GSP-Phot dereddens too little (Sects.~\ref{sec:refs} and \ref{sec:labels}). 
The variability processing of the FoV $G$ time series provides the frequency $f_\mathrm{dom}$ of the highest Lomb--Scargle peak and its false-alarm probability (FAP), and the \texttt{spurious\_signal} table the significances $\sigma_{24}$ and $\sigma_{35}$ of photometric and astrometric signals correlated with the scan angle \citep[][see also Sect.~15.19 of \citealt{gaia_doc_var}]{DR3-DPACP-164}. We also retrieved the class assigned by the supervised classification, its probability, and a flag marking the sources in its training set \citep{DR4-DPACP-258}.

From the parent sample, we selected stars in the \gdor region of the colour--magnitude diagram (CMD) that show a significant periodicity in the g-mode frequency range. 
A source was retained if
(1) $\varpi/\sigma_\varpi > 5$;
(2) $0.22 \le (G_\mathrm{BP}-G_\mathrm{RP})_0 \le 0.61$, corresponding to $T_\mathrm{eff}\approx6400$--8000\,K;
(3) $0.5 \le M_{G,0} \le 3.5$, computed from $1/\varpi$ and $A_G$;
(4) it shows no scan-angle-induced variability according to the criterion given by \citet{DR4-DPACP-298}: neither $\sigma_{24} > 7.984$, nor
$5.469 \le \sigma_{24} \le 7.984$ with $\sigma_{35} > 3.715$;
(5) $\log_{10}\mathrm{FAP} < -3$;
(6) $0.2 \le f_\mathrm{dom} \le 5$\,d$^{-1}$; and
(7) $f_\mathrm{dom}$ lies outside 3.95--4.05\,d$^{-1}$, around the frequency of the 6-h \gaia spin period.
The \gaia archive query is given in Listing~\ref{lst:initial_selection}. The initial selection contains 141\,121 sources (2.2\% of the parent sample).

Within the initial selection, three of the 18 latent dimensions are inactive: their median uncertainty exceeds their spread by more than a factor of ten. 
We discarded them. The remaining 15 dimensions encode, among other properties, the apparent magnitude: a regression on the latents predicts $G$ with a Spearman correlation of 0.91. 
This happens even though all inputs of the autoencoder were normalised, because their noise level still depends on brightness. It must be controlled when training a classifier (Sect.~\ref{sec:training}).

\subsection{Reference samples} \label{sec:refs}

We used two external samples, cross-matched to DR4 by closest neighbour. The first is the TESS classification by \citet{HeyAerts2024} of \gaia DR3 candidate non-radial pulsators from \citet{DR3-DPACP-79}. Aside from \gdor stars, \citet{HeyAerts2024}'s classifier also includes the Slowly Pulsating B (SPB) stars, which are also g-mode pulsators 
\citep{Waelkens1998,DeCatAerts2002}. 
These two classes are often taken together (GDOR/SPB) because their light curves are quite similar. Aside from these low-frequency g-mode pulsators,  rotational variables (ROT), eclipsing (EB) and contact (CONTACT) binaries, $\delta$~Sct stars (DSCT), and hybrid
$\delta$~Sct/\gdor pulsators (HYBRID) occur.  
The g-mode pulsators distilled by \citet{HeyAerts2024} were further studied by \citet{Aerts2025-frot} and \citet{Aerts2025}, who confirmed and modelled them individually. 
Since \citet{HeyAerts2024} do not separate \gdor from SPB stars, we used the ESP-HS dereddened colour: TESS g-mode pulsators with $(G_\mathrm{BP}-G_\mathrm{RP})_{0,\mathrm{ESP\text{-}HS}} < 0.1$ were considered SPB stars, and the rest, including those without ESP-HS estimates, \gdor stars (details in Sect.~\ref{sec:labels}).
The second sample consists of 378 \gdor stars from the \gaia DR4 cross-match tables \citep[][updated for DR4]{DR3-DPACP-177}, compiled from \citet{Debosscher2011}, \citet{Uytterhoeven2011} and \citet{VanReeth2015}; hereafter the cross-match sample.

Within the initial selection, the DR4 classifier rarely assigns the GDOR class to these stars (Table~\ref{tab:dr4class}). Only 0.4\% of the TESS \gdor stars are classified as GDOR, with most being classified as SOLARLIKE (63\%) or unclassified (31\%). Of the cross-match stars, 11\% are classified as GDOR, and the rest as SOLARLIKE or not at all. The TESS SPB stars that enter the selection are more often unclassified (51\%) or classified as eclipsing binaries (ECL) or ellipsoidal variables (ELL) (25\% together).
Most of the TESS g-mode pulsators were selected from the DR3 class combining $\delta$~Sct, SX~Phoenicis, and \gdor stars \citep{DR3-DPACP-165}, so for this group of stars the DR4 classification is a regression.
The TESS rotational variables are classified as SOLARLIKE even more often (87\%), and 73\% of them were part of the DR4 training set, against 1.6\% of the TESS \gdor stars.
These rotators were selected as candidate non-radial pulsators from their \gaia DR3 light curves, and only their TESS photometry revealed rotation. Their presence in the training set may therefore have contributed to the SOLARLIKE class assigned to g-mode pulsators.
Other effects are likely to play a role as well, such as the concentration of the \gdor training examples in the \textit{Kepler} field as stated by \citet{DR4-DPACP-258}.

\begin{table}
  \caption{\gaia DR4 classification of the reference samples within the initial selection (percentages).}
  \label{tab:dr4class}
  \centering
  \setlength{\tabcolsep}{4pt}
  \begin{tabular}{lrrrr}
    \hline\hline
    DR4 class & \multicolumn{1}{c}{TESS} & \multicolumn{1}{c}{TESS} & \multicolumn{1}{c}{TESS} & \multicolumn{1}{c}{XM} \\
              & \multicolumn{1}{c}{\gdor} & \multicolumn{1}{c}{SPB} & \multicolumn{1}{c}{ROT} & \\
    \hline
    SOLARLIKE       & 62.8 & 21.6 & 86.9 & 45.0 \\
    unclassified    & 31.1 & 51.1 &  9.3 & 43.7 \\
    ECL             &  5.1 & 19.0 &  2.7 &  0.0 \\
    GDOR            &  0.4 &  0.0 &  0.0 & 11.3 \\
    other           &  0.6 &  8.2 &  1.1 &  0.0 \\
    \hline
    in training set &  1.6 &  1.7 & 73.4 &  8.6 \\
    $N$             & 5246 & 231 & 1273 & 151 \\
    \hline
  \end{tabular}
  \tablefoot{TESS \gdor and SPB: g-mode pulsators of \citet{HeyAerts2024} separated with ESP-HS (Sect.~\ref{sec:refs}); TESS \gdor excludes the six stars with ESP-HS colours between 0.1 and 0.22 and the nine massive \citet{Aerts2025} stars, and includes the 350 stars removed from the positive examples (Sect.~\ref{sec:labels}). XM: cross-match \gdor stars. ``Other'' comprises ELL, ACV ($\alpha^2$~Canum Venaticorum variables), and CP (chemically peculiar stars). ``In training set'' refers to the DR4 supervised classifier.}
\end{table}

\subsection{Effect of the selection} \label{sec:selection_effect}

\begin{figure*}
  \centering
  \includegraphics[width=\textwidth]{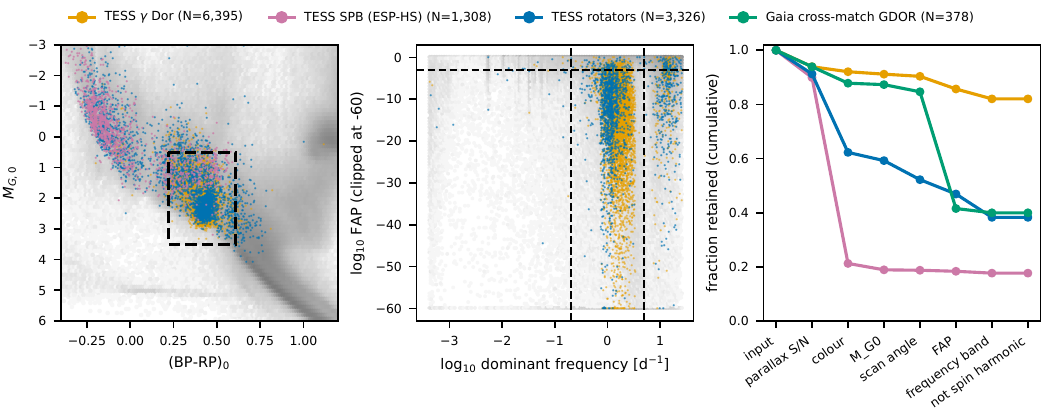}
  \caption{Initial selection.
  (a) Dereddened colour--magnitude diagram of the parent sample with $\varpi/\sigma_\varpi>5$ (grey density), with the TESS \gdor stars, SPB stars, and rotational variables overplotted. The dashed box marks the colour and
  absolute-magnitude limits.
  (b) False-alarm probability of the dominant Lomb--Scargle peak versus its frequency $f_\mathrm{dom}$, for sources inside the box that pass the scan-angle criterion.
  Values below $\log_{10}\mathrm{FAP}=-60$ are plotted at $-60$.
  Dashed lines mark the FAP and frequency limits.
  (c) Cumulative fraction of each reference sample retained after each cut.}
  \label{fig:selection}
\end{figure*}

Figure~\ref{fig:selection} shows how the cuts act on the parent sample and on the reference samples. The selection retains 82\% of the TESS \gdor stars, 38\% of the TESS rotators, 40\% of the cross-match stars, and 18\% of the TESS SPB stars.
The colour window removes only 2\% of all TESS \gdor stars but 69\% of all SPB stars (Fig.~\ref{fig:selection}c). The SPB stars that pass it, 231 of which remain after all cuts, do so because GSP-Phot underestimates their extinction: ESP-HS gives a median $E(G_\mathrm{BP}-G_\mathrm{RP})$ larger by 0.46\,mag for the SPB stars of \citet{HeyAerts2024}. 
More generally, of the sources in the initial selection with ESP-HS estimates, 51\% are bluer than the colour window according to ESP-HS, so the selection contains hot stars that the GSP-Phot dereddening places inside it. Of these, only the TESS SPB stars are negative examples (Sect.~\ref{sec:labels}); for the others we provide an auxiliary score (Sect.~\ref{sec:hot}).
Most cross-match stars are lost at the FAP cut: many low-amplitude \gdor stars known from \textit{Kepler} have no significant periodicity in the sparse \gaia sampling. The frequency cut removes the g-mode pulsators whose dominant \gaia frequency is an alias of the scanning law, mainly near $12\pm f$\,d$^{-1}$.
Among significant signals, $f_\mathrm{dom}$ shows narrow excesses at multiples of 4\,d$^{-1}$ that are absent from the TESS g-mode pulsators. In DR4, 44\% of the initial selection is unclassified, 25\% is classified as ECL, 25\% as SOLARLIKE, and only 100 sources as GDOR.

\subsection{TESS light curves} \label{sec:tess_data}

We used TESS light curves to refine the labels of the classifier (Sect.~\ref{sec:labels}) and to validate the catalogue (Sect.~\ref{sec:tess}). 
We took the TESS-\gaia Light Curves \citep[TGLC;][]{Han_2023} from the Barbara A. Mikulski Archive for Space Telescopes (MAST) through the \gaia DR3 identifiers. Other data products are available on MAST for some of the sources without TGLC light curves, but we selected only TGLC for a homogeneous analysis.
We used the TGLC aperture flux rather than the calibrated aperture flux. The calibration removes trends with a biweight filter with a 1\,d window, which introduces systematic signals at 0.9--1\,d$^{-1}$ in the middle of the \gdor frequency range \citep{lops2catalogue} and suppresses variability below about 1\,d$^{-1}$. 

We analysed each TESS sector as a separate light curve and extracted three frequencies by prewhitening, the first, $f_1$, being the highest-amplitude significant peak. We considered a frequency significant when its signal-to-noise ratio (S/N) against the local noise level is at least 4\footnote{The empirical criterion of \citet{Breger1993}, widely used for frequencies extracted by prewhitening.}. 
We also measured the amplitude at fixed frequencies, such as $f_\mathrm{dom}$ and $f_1/2$.  A coherent signal at $f_1/2$, measured by the amplitude ratio $A(f_1/2)/A(f_1)$, means that $f_1$ is the first harmonic of the true period, as for rotational variables with two spot groups and for ellipsoidal and eclipsing binaries, whose dominant TESS frequency is often twice the orbital frequency. Appendix~\ref{app:tess} describes the processing in detail.

\section{Classifier} \label{sec:classifier}

\subsection{Labels} \label{sec:labels}

Positive examples are the TESS \gdor stars defined in Sect.~\ref{sec:refs}. Of the 5\,492 TESS g-mode pulsators in the initial selection, 231 are SPB stars, which become negative examples. The six with ESP-HS colours between 0.1 and 0.22, the blue limit of the selection, are left unlabelled because their class is uncertain, as are the nine stars of \citet{Aerts2025} with masses above 2.5\,M$_\odot$ that are not identified as SPB stars by ESP-HS; their masses are inconsistent with their position in our dereddened CMD. This leaves 5\,246 TESS \gdor stars (Table~\ref{tab:dr4class}). 
TESS g-mode pulsators without ESP-HS estimates, 98\% of the positives, cannot be checked for SPB contamination. An auxiliary classifier trained on the ESP-HS colours (Sect.~\ref{sec:hot}) suggests that 291 of them (6\%) may be hotter than the colour window.
 
The TESS light curves show that some of these stars are binaries (Sect.~\ref{sec:tess_data}). We visually inspected the TESS light curves of 246 positives and classified 91 of them as binaries. 
Among the uninspected positives, we also classified as binaries the 212 with a significant signal at $f_1/2$ (Appendix~\ref{app:catalogue}), a rule that agrees with the visual classification for 67 of 71 inspected stars. 
These 303 binaries become negative examples. Another 47 positives are left unlabelled: 27 possible blends, 5 rotational variables, and 15 with inconclusive or poor light curves. This leaves 4\,896 positives. They include 44 stars that \citet{HeyAerts2024} classify as hybrid $\delta$~Sct/\gdor pulsators but \citet{Aerts2025} model as g-mode pulsators; the other hybrids of \citet{HeyAerts2024} are left unlabelled.
 
Negative examples are the stars that \citet{HeyAerts2024} classify as rotational variables, eclipsing or contact binaries, or $\delta$~Sct stars, the SPB stars and binaries defined above, and the sources assigned with probability $>0.95$ to any DR4 class other than SOLARLIKE, GDOR, and S (short timescale). Because our targets are stars whose dominant variability is g-mode pulsation, stars whose dominant TESS signal is rotation or binarity count as negatives even if they also pulsate. 
The DR4 SOLARLIKE class is excluded because it contains many \gdor stars: within the initial selection, 9.1\% of its members are TESS \gdor stars. The 135 cross-match stars without a TESS classification are held out from training; the other 16 are labelled by their TESS class (15 positives and one binary).
 
In total, the training set contains 4\,896 positives, 2\,123 TESS-classified negatives (1\,273 rotational variables, 593 binaries, 231 SPB stars, and 26 $\delta$~Sct stars), and 26\,066 DR4-classified negatives, mostly eclipsing binaries (24\,142). The binaries comprise the 290 eclipsing or contact binaries of \citet{HeyAerts2024} and the 303 binaries identified above.
 
\subsection{Features and training} \label{sec:training}

Each source is described by its 15 active latent features and its dominant Lomb--Scargle frequency $f_\mathrm{dom}$. As the labelled stars are brighter on average than the initial selection, the apparent magnitude, or any feature correlated with it, could bias the classifier towards using brightness as a proxy for class membership. We therefore do not use $G$ as a feature. 
The latents, however, also encode magnitude, and the training weights described below remove this remaining dependence.
Appendix~\ref{app:features} shows that most of the separation between g-mode pulsators and rotational variables comes from the latent features.

We use the gradient-boosted decision-tree classifier of scikit-learn \citep{scikit-learn}, an ensemble of decision trees trained in sequence, each correcting the errors of the previous ones. Each positive example has unit weight. The DR4-classified negatives, mostly eclipsing binaries, outnumber the TESS-classified ones by a factor of 12. Without reweighting, the classifier would mainly learn to reject eclipsing binaries, which are easily separated from g-mode pulsators, rather than rotational variables, the hardest contaminant. 
We therefore give each of the two groups half of a total negative weight equal to that of the positives. Within each group, the negatives are reweighted to follow the $G$ distribution of the positives (in 0.25-mag bins, with the weight ratio capped at 5), so that apparent magnitude cannot separate the classes.

Every source in the initial selection receives an out-of-fold score from a five-fold cross-validation. The folds are grouped by HEALPix level-4 pixels ($\approx13$\,deg$^2$), larger than the \gaia field of view, so that sources sharing the same time sampling are rarely split between training and test sets. 

\section{The catalogue} \label{sec:catalogue}

\subsection{Selection thresholds} \label{sec:thresholds}

We measure how well the out-of-fold scores separate the classes with the area under the receiver operating characteristic curve (AUC). The AUC is the probability that a randomly chosen positive receives a higher score than a randomly chosen negative example; it is 1 for a perfect separation and 0.5 for a random one.
The scores separate TESS \gdor stars from all negatives with an AUC of 0.99, from SPB stars with 0.97, and from TESS rotational variables, which overlap with them in colour, luminosity, and frequency, with 0.91.
Rotational variables are thus the hardest contaminant to separate, and they become more frequent towards faint magnitudes: in the TESS samples, the number of rotators per \gdor star rises from 0.06 at $G<13$ to 0.54 at $G=14$--15.
We therefore set the score threshold separately for $G<13$, 13--14, and 14--15, at a fixed false-positive rate (FPR) on the TESS rotators: 5\% for the main catalogue and 2\% for a high-purity subsample. 
The main catalogue contains 22\,315 sources, 16\,928 of which form the high-purity subsample.

\subsection{Completeness and purity} \label{sec:completeness}

Table~\ref{tab:thresholds} lists, per magnitude bin, the recall (i.e.~the true positive rate) of the TESS \gdor stars and of the cross-match \gdor stars, together with the false-positive rates on TESS rotators, binaries, and SPB stars.
In the main catalogue, the recall of TESS \gdor stars drops from 0.83 at $G<13$ to 0.44 at $G=14$--15. The cross-match stars, which were not used for training, give a similar recall at $G<13$ (0.81). At $G=13$--14 their recall is lower (0.47), though there are only 43 of them in that bin.

We estimate the purity with respect to the TESS-classified contaminants as
\begin{equation}
  P = \frac{R}{R + \sum_c \mathrm{FPR}_c\, n_c/n_\gamma}, \qquad c \in \{\mathrm{rot}, \mathrm{bin}, \mathrm{SPB}\},
  \label{eq:purity}
\end{equation}
where $R$ is the recall, $\mathrm{FPR}_c$ the false-positive rate on class $c$, and $n_c/n_\gamma$ is the number of TESS stars of class $c$ per TESS \gdor star in each magnitude bin. This gives $P\approx0.97$, 0.96, and 0.92 for the main catalogue in the three bins, and 0.98, 0.97, and 0.94 for the high-purity subsample. These values are upper limits, because they assume that the contaminant
ratios in the TESS samples are representative of the initial selection.
Binaries reduce the purity by at most 2.5\%, and SPB stars, whose false-positive rate is below that of the rotators in all bins, by at most 0.1\%.

\begin{table*}
  \caption{Performance of the selection per magnitude bin.}
  \label{tab:thresholds}
  \centering
  \begin{tabular}{llcccccccc}
    \hline\hline
    $G$ & Tier & $R_\mathrm{TESS}$ & $R_\mathrm{A25}$ & $R_\mathrm{XM}$ & $\mathrm{FPR}_\mathrm{rot}$ &
    $\mathrm{FPR}_\mathrm{bin}$ & $\mathrm{FPR}_\mathrm{SPB}$ & $P$ & $N$ \\
    \hline
    $<13$  & main & 0.83 & 0.86 & 0.81 & 0.05 & 0.15 & 0.02 & 0.97 & 12\,149 \\
           & high & 0.81 & 0.84 & 0.78 & 0.03 & 0.13 & 0.02 & 0.98 & 11\,593 \\
    13--14 & main & 0.57 & 0.57 & 0.47 & 0.05 & 0.09 & 0.00 & 0.96 & 5\,416 \\
           & high & 0.38 & 0.50 & 0.37 & 0.02 & 0.05 & 0.00 & 0.97 & 2\,996 \\
    14--15 & main & 0.44 & --   & --   & 0.05 & 0.11 & 0.00 & 0.92 & 4\,750 \\
           & high & 0.27 & --   & --   & 0.02 & 0.05 & 0.00 & 0.94 & 2\,339 \\
    \hline
    all    & main & 0.64 & 0.86 & 0.67 & 0.05 & 0.12 & 0.01 &      & 22\,315 \\
           & high & 0.53 & 0.84 & 0.63 & 0.02 & 0.09 & 0.01 &      & 16\,928 \\
    \hline
  \end{tabular}
  \tablefoot{$R$: out-of-fold recall of the TESS \gdor stars (g-mode pulsators of \citet{HeyAerts2024} and \citet{Aerts2025} excluding SPB stars), of their subset from \citet{Aerts2025} (A25), and of the 135 cross-match \gdor stars without a TESS classification (XM). 
  FPR: false-positive rate on TESS rotators (fixed by construction, up to the discreteness of the 118 rotators at $G<13$), binaries (eclipsing and contact binaries of \citet{HeyAerts2024} and TESS g-mode pulsators reclassified as binaries, Sect.~\ref{sec:labels}), and SPB stars.
  $P$: purity estimate, Eq.~(\ref{eq:purity}), an upper limit (see text); $N$: number of catalogue members.
  Recalls are omitted for bins with fewer than 10 stars (e.g. 4 cross-match stars at $G>14$).}
\end{table*}

\begin{figure}
  \centering
  \includegraphics[width=\columnwidth]{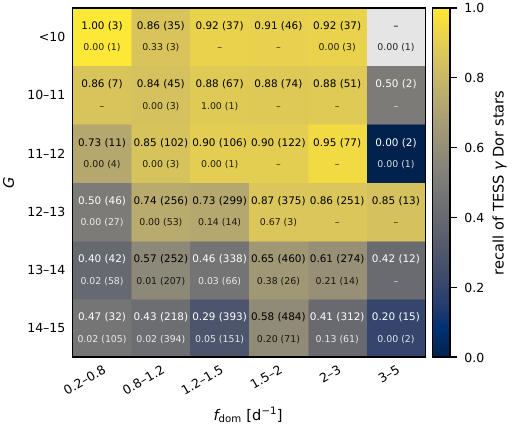}
  \caption{Selection function of the main catalogue per bin of $G$ and $f_\mathrm{dom}$.
  Colour and upper number: recall (true-positive rate) of TESS \gdor stars. Lower number: false-positive rate of TESS rotators.
  Numbers in parentheses give the number of stars of each kind per bin. Grey bins contain no TESS \gdor stars.}
  \label{fig:selfunc}
\end{figure}

The completeness also depends on the dominant frequency. Figure~\ref{fig:selfunc} shows the recall of TESS g-mode pulsators as a function of $G$ and $f_\mathrm{dom}$. 
Besides decreasing towards faint magnitudes, the recall is lower below $\approx1.5$\,d$^{-1}$ than above. Rotational variables are concentrated at these low frequencies, so the classifier requires stronger evidence before accepting a source there.
 
The \citet{Aerts2025} stars are a more strictly vetted subset of the TESS g-mode pulsators: their g-mode pulsation was confirmed and modelled individually. 
Of the 4\,896 positive examples, 1\,522 are \citet{Aerts2025} stars. Their recall is 0.86 for the main catalogue and 0.84 for the high-purity subsample, against 0.64 and 0.53 for all TESS \gdor stars. This difference reflects their brightness: within the same magnitude bin, the recall of the main catalogue exceeds that of all TESS \gdor stars by only 0.03 at $G<13$, and is the same at $G=13$--14.
We nevertheless train on all TESS \gdor stars, for two reasons. First, the \citet{Aerts2025} stars are mostly brighter than $G\approx13$, so they would leave the faint half of the initial selection with few positive examples. Second, our TESS negatives come from the same classification and the same parent selection as the g-mode pulsators, so training on all of them keeps positives and negatives subject to the same selection.
The classifier then cannot learn the additional vetting criteria of \citet{Aerts2025} as a difference between classes. 
Since, for the main catalogue, the recalls of the \citet{Aerts2025} stars and of all TESS \gdor stars agree within each magnitude bin, we take the recall of the TESS \gdor stars per bin as our estimate of the completeness: 0.83, 0.57, and 0.44 for the main catalogue at $G<13$, 13--14, and 14--15. The higher overall recall of the \citet{Aerts2025} stars (0.86) is that of bright stars.

The \citet{Aerts2025} stars also allow us to express the selection function in terms of stellar properties. Their near-core rotation rates are derived from their dominant frequency, which is  interpreted as a prograde dipole gravito-inertial mode by \citet{Aerts2025-frot}. Their masses and evolutionary stages are taken from  \citet{Fritzewski2024}, who extracted them from 
a grid of evolutionary models by using the near-core rotation rate $f_\mathrm{rot}$, along with the effective temperature and luminosity from {\it Gaia\/} DR3 as the three observables.
The recall of the main catalogue increases from 0.84 for $f_\mathrm{rot}\approx0.57$\,d$^{-1}$ to 0.90 for $f_\mathrm{rot}\approx1.65$\,d$^{-1}$, and decreases from 0.91--0.93 for $X_\mathrm{c}/X_\mathrm{ini}>0.75$ to 0.71 for $X_\mathrm{c}/X_\mathrm{ini}\approx0.48$. 
The two trends are related, since more evolved stars in this sample have lower dominant frequencies. In mass, the recall is 0.86--0.92 up to 1.58\,M$_\odot$ and drops to 0.67 for the 281 more massive stars (median 1.64\,M$_\odot$). Since masses and $X_\mathrm{c}$ are derived from their position in the Hertzsprung–Russell diagram (HRD), these trends largely reflect the lower recall of luminous stars (Sect.~\ref{sec:hot}). The catalogue therefore under-represents slowly rotating, evolved, and luminous \gdor stars.

\subsection{Composition and properties} \label{sec:properties}

Of the 22\,315 sources in the main catalogue, 18\,888 (85\%) are neither in the reference samples nor classified as GDOR in DR4.  In DR4, 55.6\% of them are unclassified and 43.6\% are classified as SOLARLIKE. The remaining 0.8\% are mostly ECL sources, with classification probabilities below the limit of 0.95 used for the negative examples, and sources of the short-timescale class S.
Conversely, the catalogue contains 92 of the 100 DR4 GDOR sources in the initial selection (89 in the high-purity subsample), although this class was not used for training.
The catalogue therefore consists mainly of \gdor candidates that the DR4 classifier either did not classify or assigned to the SOLARLIKE class.
Its members are distributed over the whole sky, concentrated towards the Galactic plane (Fig.~\ref{fig:sky}), whereas the DR4 GDOR sources are concentrated in the \textit{Kepler} field. The median magnitude of the catalogue is $G=12.9$. Within the CMD box that encloses the 90\% contour of the members, \gaia DR4 lists 529\,512 sources with $G<15$ and $\varpi/\sigma_\varpi>5$. Of these, 243 (0.05\%) are classified as GDOR in DR4 and 20\,684 (3.9\%) are members of our main catalogue.

\begin{figure*}
  \centering
  \includegraphics[width=\textwidth]{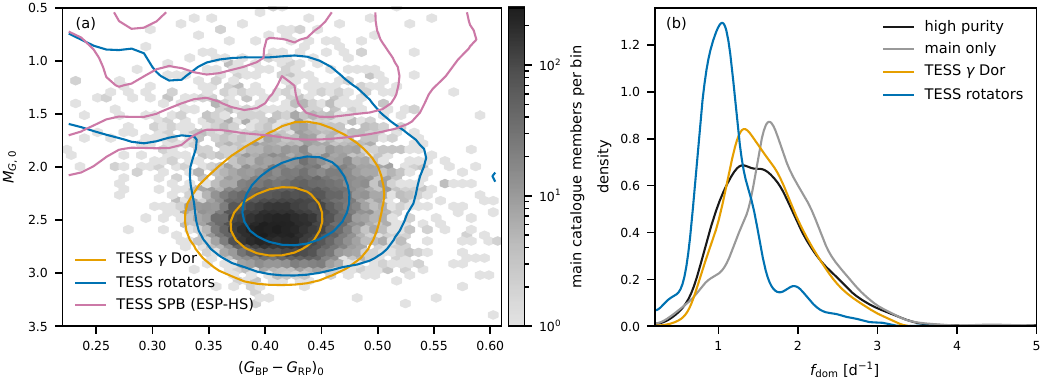}
  \caption{
  Properties of the catalogue. 
  (a) Distribution of the members of the main catalogue in the CMD (number per cell, logarithmic scale; cells without members are left blank), with the 50\% and 90\% contours of the TESS \gdor stars, rotators and SPB stars.
  (b) Kernel density estimates of $f_\mathrm{dom}$ (Gaussian kernel of width 0.1\,d$^{-1}$) for high-purity members, other members of the main catalogue, TESS \gdor stars and TESS rotators.
}
  \label{fig:catalogue}
\end{figure*}

Figure~\ref{fig:catalogue}a shows the distribution of the main catalogue in the CMD. Its members concentrate at $(G_\mathrm{BP}-G_\mathrm{RP})_0\approx0.42$ and $M_{G,0}\approx2.6$, where the TESS \gdor stars lie, and 90\% of them have colours between 0.37 and 0.47 and absolute magnitudes between 2.0 and 2.8, a much smaller region than the selection window. 
Members are rare towards the blue edge of the window: 0.1\% have $(G_\mathrm{BP}-G_\mathrm{RP})_0<0.28$, against 6.5\% of the initial selection. They are also rare above the locus ($M_{G,0}<2.0$; 5.9\%, against 41.5\% of the initial selection; Sect.~\ref{sec:hot}), along the luminous edge of the window where the SPB stars that enter the selection lie. 
Colour and absolute magnitude are not features of the classifier, but the latent variables also encode the XP spectra, so this structure is learned from the labelled stars rather than imposed by the selection.

The distribution of $f_\mathrm{dom}$ of the high-purity subsample follows that of the TESS \gdor stars, including below 1.5\,d$^{-1}$, where rotators dominate (Fig.~\ref{fig:catalogue}b).
Members of the main catalogue outside the high-purity subsample have slightly higher dominant frequencies (median 1.75\,d$^{-1}$, against 1.56\,d$^{-1}$ for the high-purity subsample and 1.54\,d$^{-1}$ for the TESS \gdor stars), because the classifier is less strict where rotators are rare (Sect.~\ref{sec:completeness}).

For stars whose dominant mode is a prograde dipole mode with an amplitude above 4\,mmag and $0.7<f_\mathrm{dom}<3.2$\,d$^{-1}$, \citet{Aerts2025-frot} derived the near-core rotation frequency from
\begin{equation}
    f_\mathrm{rot} = 0.836^{+0.023}_{-0.027}\,f_\mathrm{dom} - 0.272^{+0.041}_{-0.035}\,\mathrm{d}^{-1}.
    \label{eq:fdom_frot_fit_A25}
\end{equation}
Applied to the 13\,269 new high-purity members that meet these conditions, Eq.~(\ref{eq:fdom_frot_fit_A25}) gives a median $f_\mathrm{rot}$ of 1.04\,d$^{-1}$ (16th--84th percentiles 0.63--1.58\,d$^{-1}$), against 0.98\,d$^{-1}$ (0.65--1.49\,d$^{-1}$) for the 1\,661 \citet{Aerts2025} stars in the initial selection, in line with their distribution \citep[][Fig.~5]{Aerts2025-frot} for a sample eight times larger. The other members of the main catalogue rotate faster (median 1.19\,d$^{-1}$), as expected from their higher dominant frequencies. Individual values rely on the assumption that the dominant mode is a prograde dipole mode.

\subsection{Hot stars and luminous members} \label{sec:hot}

The \gdor locus of the catalogue peaks at $M_{G,0}\approx2.6$. We call members with $M_{G,0}<2.0$, brighter than 94\% of the main catalogue, luminous or above the locus; there are 1\,314 of them (5.9\%). Hot stars that GSP-Phot dereddens too little would accumulate in this region (Sect.~\ref{sec:selection_effect}), but they are rare among the members. Only 77 members (0.3\%) have ESP-HS estimates, against 12\% of the initial selection, and their ESP-HS and GSP-Phot reddenings agree (median difference $-0.01$\,mag). Of these, 20 are bluer than the colour window according to ESP-HS, including 3 of the 44 with $M_{G,0}<2.0$.

Since ESP-HS estimates are available for only 12\% of the initial selection, we trained an auxiliary classifier on the same latent features, to predict whether the ESP-HS colour is bluer than the window. It was trained on the 16\,738 sources with ESP-HS estimates, 51\% of which are bluer than the window, and reaches an out-of-fold AUC of 0.93. We provide its output $p_\mathrm{hot}$ for all sources. For sources without ESP-HS estimates it is an extrapolation and, because hot stars are much rarer among them than in its training set, an overestimate. 5.5\% of the members of the main catalogue have $p_\mathrm{hot}>0.5$, against 12.2\% of the rejected sources in the initial selection.

To characterise the luminous members, we compare members inside and outside the region of the CMD that encloses 90\% of them, and split the latter into those above the locus and the rest. Members above the locus are not explained by extinction errors: their median GSP-Phot extinction is slightly lower than that of members inside the region (0.25 against 0.26\,mag in the high-purity subsample). Nor are they explained by distance errors, since TESS \gdor stars above the locus have a median parallax S/N of 52, which corresponds to 0.04\,mag in $M_{G,0}$.
Of the members above the locus that have TESS classifications, 82\% are TESS \gdor stars and 18\% hybrids, against 97\% and 4\% inside the region (the hybrids modelled as g-mode pulsators by \citet{Aerts2025} count in both groups).

The TESS \gdor stars above the locus are more evolved and more massive: the 26 of them in \citet{Aerts2025} have a median $X_\mathrm{c}/X_\mathrm{ini}$ of 0.37 and a median mass of 1.72\,M$_\odot$, against 0.73 and 1.53\,M$_\odot$ inside the region, as expected for \gdor stars approaching the end of the main sequence. As these parameters are derived from the HRD position, this is a consistency check rather than independent evidence. 
Unresolved companions also contribute: 9.1\% of these stars have a renormalised unit weight error (RUWE) above 1.4, against 3.6\% inside the region.
Binaries are frequent among luminous stars. Of the luminous TESS g-mode pulsators, we removed 41\% of those bluer than $(G_\mathrm{BP}-G_\mathrm{RP})_0=0.33$ and 23\% of the redder ones from the positive examples, mostly as binaries, against 3.5\% of the fainter ones (Sect.~\ref{sec:labels}). The classifier learns this from the labels and accepts few luminous stars: the recall of the remaining luminous TESS \gdor stars is 0.21 (495 stars). The catalogue therefore contains few luminous binaries, but also few luminous \gdor stars.

\section{Validation with TESS light curves} \label{sec:tess}

We validated our \gaia classification by comparing the \gaia dominant frequency $f_\mathrm{dom}$ with the frequencies of the TESS light curves (Sect.~\ref{sec:tess_data}), which are available for all but 5.1\% of the 22\,315 members of the main catalogue.
As references we used the TESS \gdor stars, rotational variables and binaries that serve as labels (Sect.~\ref{sec:labels}): 4\,895 stars with 13\,710 light curves (one positive has no usable light curve), 1\,273 stars with 3\,484, and 593 stars with 1\,859, respectively. 
Catalogue members that are labelled examples, before or after the relabelling of Sect.~\ref{sec:labels}, or in the cross-match sample are not counted as members here, which leaves 14\,243 high-purity members and 4\,827 other members. Together they include 182 stars not counted as new in Sect.~\ref{sec:properties}: 122 hybrids of \citet{HeyAerts2024}, 59 DR4 GDOR sources, and one unlabelled star of \citet{Aerts2025}. Of the high-purity and other members, 94.1\% and 93.8\% have TGLC light curves (36\,550 and 11\,619 light curves). 
Two frequencies agree when they differ by less than $1.5/T$, with $T$ the length of the light curve (0.055\,d$^{-1}$ for 27\,d), and each light curve gets the first applicable outcome: no TESS signal (S/N of $f_1$ below 4); same ($f_1$ agrees with $f_\mathrm{dom}$); other top-3 ($f_2$ or $f_3$, with S/N $\geq 4$, agrees); factor 2 ($f_\mathrm{dom}$ agrees with $2f_1$ or $f_1/2$); \gaia alias ($f_\mathrm{dom}$ agrees with $|f_1 \pm 4k|$\,d$^{-1}$, $k=1,2$, from the 6\,h spin period of \gaia); or different.

\begin{figure*}[t]
  \centering
  \includegraphics[width=\textwidth]{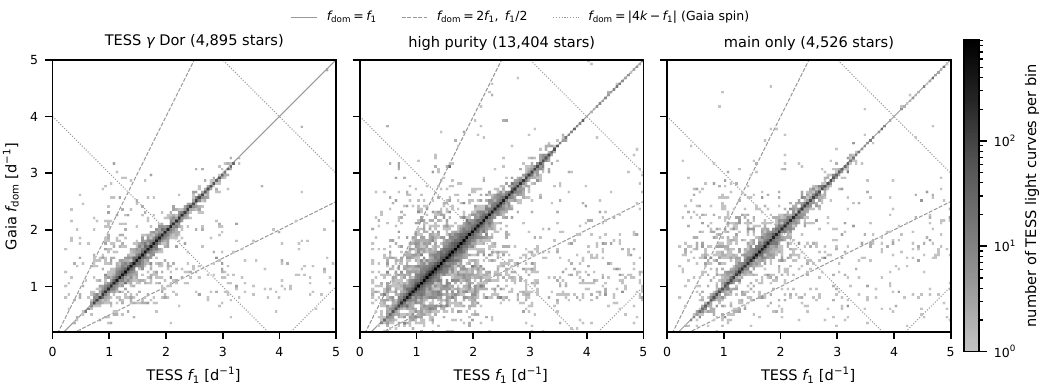}
  \caption{TESS dominant frequency $f_1$ against the \gaia dominant frequency $f_\mathrm{dom}$: number of TESS light curves per $0.05 \times 0.05$\,d$^{-2}$ bin, on a logarithmic scale, for the TESS g-mode pulsators, high-purity members and other members of the main catalogue. Catalogue members with a TESS classification appear only in their reference group. The lines mark $f_\mathrm{dom} = f_1$, $2f_1$ and $f_1/2$, and the \gaia spin aliases $|k \times 4 - f_1|$\,d$^{-1}$, $k = 1, 2$.}
  \label{fig:freq_freq}
\end{figure*}

TESS $f_1$ agrees with $f_\mathrm{dom}$ in 76.2\% and 72.8\% of the light curves of high-purity and other members, and $f_2$ or $f_3$ in a further 12.7\% and 12.6\% (83.2\% and 8.9\% for the TESS \gdor stars; Fig.\,\ref{fig:freq_freq}). Taking for each star the most common outcome over its light curves, $f_1$ agrees for 82.4\% of the high-purity members, 79.0\% of the other members and 89.8\% of the TESS \gdor stars, in line with the 80\% agreement between TESS and \gaia DR3 found by \citet{HeyAerts2024}. 
Figure~\ref{fig:tglc_lc} shows examples of TESS light curves of catalogue members. Factor-2 relations and \gaia aliases are rare (at most 0.5\% and 0.3\% of the light curves), and 3.5\% and 5.2\% of the light curves show no significant TESS signal, mostly for faint stars. The remaining 7.1\% and 8.7\% may partly be blends, since a TESS pixel (21\arcsec) can include a variable neighbour. Since \gaia resolves such neighbours, we flag stars whose TESS signal is absent from the \gaia photometry as possible blends. The flag and the TESS frequencies are included in the catalogue (Appendix~\ref{app:catalogue}).

\begin{figure}
  \centering
  \includegraphics[width=\columnwidth]{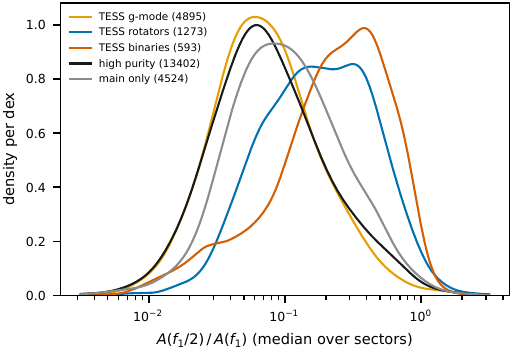}
  \caption{Kernel density estimates of the amplitude ratio of the TESS half-dominant frequency to the dominant frequency, $A(f_1/2)/A(f_1)$, on a logarithmic scale, one value per star (median over its light curves), without a significance cut, for high-purity members, other members of the main catalogue, TESS \gdor stars, TESS rotators and TESS binaries, with a Gaussian kernel of width 0.1\,dex. Two members of each group, with $f_1/2$ below 0.2\,d$^{-1}$, are omitted.}
  \label{fig:power_ratios}
\end{figure}

To investigate potential contamination of our \gdor candidates by binaries and rotational variables, we used the amplitude ratio $A(f_1/2)/A(f_1)$ (Sect.~\ref{sec:tess_data}). Figure~\ref{fig:power_ratios} shows its distributions. 
The high-purity candidates have the narrowest distribution, concentrated at low ratios, and are close to the TESS \gdor stars. Other catalogue members show a broader distribution with a heavier tail towards high ratios, which could be due to significant power in a forest of peaks around $f_1/2$, or to some misclassified rotational variables, a common confusion in automated g-mode detection pipelines; Fig.~\ref{fig:tglc_lc} (bottom row) shows a rotational variable just below the threshold. 
The TESS rotators and binaries show the broadest distributions, with the heaviest tails. The reference distributions are partly shaped by our labelling: TESS g-mode pulsators with a significant signal at $f_1/2$ were moved to the binaries (Sect.~\ref{sec:labels}), which truncates the distribution of the TESS \gdor stars at high ratios and gives 212 of the 593 binaries a high ratio by selection. 
The members were not selected on this ratio, so their distributions are the independent result. Although the overlap between the distributions limits the power of this feature alone to separate \gdor stars from contaminants, the shift to lower ratios supports the purity of our \gaia catalogue, particularly for the high-purity targets.
Stars with a significant signal at $f_1/2$ are flagged in the catalogue as possible binaries (Appendix~\ref{app:catalogue}).

\begin{figure}
  \centering
  \includegraphics[width=\columnwidth]{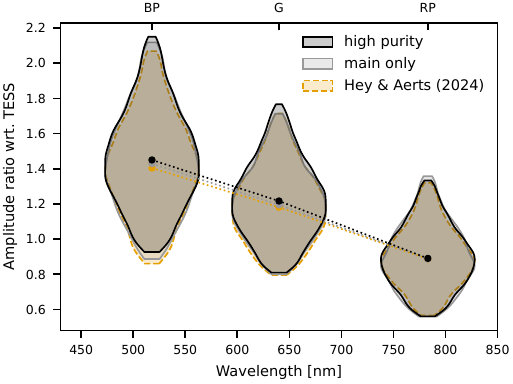}
  \caption{Amplitude ratios of the three \gaia bands with respect to TESS for high-purity members (black), other members of the main catalogue (grey), and g-mode pulsators from \citet[][yellow]{HeyAerts2024}. The violins represent the 5-95 percentile of the distributions, while the lines connect their medians.}
  \label{fig:amp_ratios}
\end{figure}

For the stars whose TESS $f_1$ agrees with $f_\mathrm{dom}$, we measured the amplitude at $f_\mathrm{dom}$ in the \gaia $G$, $G_\mathrm{BP}$ (330--680\,nm), and $G_\mathrm{RP}$ (630--1050\,nm) time series and in the TESS light curve by fitting a sinusoid at that fixed frequency, converted the \gaia amplitudes to ppt, and computed their ratios to the TESS amplitude \citep[for asteroseismic applications see Sect.~8.1 of][]{AertsTkachenko}. We used one light curve per star, the most recent one, processed as described in Sect.~\ref{sec:tess_data}, so that each star contributes one ratio per band. Figure~\ref{fig:amp_ratios} compares the ratios of the high-purity and other members, from which the stars of \citet{HeyAerts2024} are excluded, with those of the \gdor stars of \citet{HeyAerts2024}. Two-sample Kolmogorov--Smirnov tests find differences that are significant but small. For the other members, the $G_\mathrm{BP}$ and $G_\mathrm{RP}$ distributions differ ($D_\mathrm{KS}=0.04$, $p=0.001$ and 0.002), with medians within 0.02 and 0.001 of those of the \citet{HeyAerts2024} stars. For the high-purity members, the $G_\mathrm{BP}$ and $G$ distributions differ ($D_\mathrm{KS}=0.06$, $p<10^{-12}$), with medians higher by 0.04 and 0.03. In all groups the ratio decreases from $G_\mathrm{BP}$ to $G_\mathrm{RP}$, as expected for variability dominated by temperature changes, and consistent with low-degree ($\ell\le2$) g~modes \citep{dupret2005} and with prograde dipole modes \citep[][their Fig.~11]{AertsTkachenko}, although amplitude ratios alone depend only weakly on the mode degree. The longer baseline of \gaia DR4 reduces the uncertainties of such ratios, which makes them a promising tool for identifying low-order modes, as done by \citet{fritzewski2025} for $\beta$~Cep stars.

\begin{figure}
  \centering
  \includegraphics[width=\columnwidth]{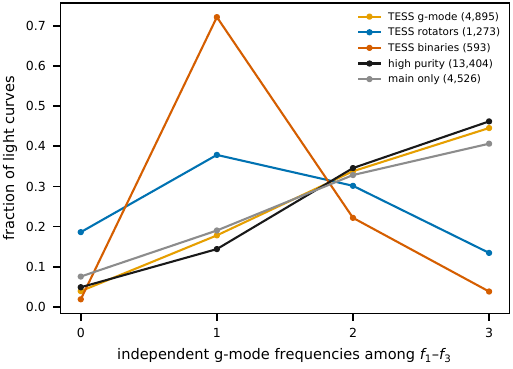}
  \caption{Number of independent g-mode frequencies among the three frequencies extracted from each TESS light curve (S/N $\geq4$, 0.2--5\,d$^{-1}$, not a harmonic, subharmonic or combination of another; 0 when $f_1$ is not significant or lies outside this range), as a fraction of the light curves of each group. The number of stars is given in the legend.}
  \label{fig:multiperiodicity}
\end{figure}

The TESS light curves also show whether the stars are multiperiodic, as expected for \gdor stars, which pulsate in several g~modes at once. We call a prewhitened frequency independent when it is significant (S/N $\geq4$), lies in the g-mode range 0.2--5\,d$^{-1}$, and is not within $1.5/T$ of a previously extracted frequency, of its harmonics or subharmonics ($2f$, $3f$, $f/2$, $f/3$), or of a sum or difference of two of them. 
Figure~\ref{fig:multiperiodicity} shows how many of the three extracted frequencies are independent in each light curve. All three are independent in 46\% of the light curves of the high-purity members, 45\% of those of the TESS \gdor stars, and 41\% of those of the other members, against 13\% for the TESS rotators and 4\% for the TESS binaries. Per star, taking the most common value over its light curves, the fractions are 52\%, 51\%, 47\%, 14\%, and 5\%. Reweighting each group to the magnitude distribution of the other members gives 0.47--0.48 for the members and the TESS \gdor stars and 0.15 for the rotators, so the difference is not due to the fainter rotators. 
Among the light curves with three significant frequencies, $f_2$ or $f_3$ is a harmonic, subharmonic, or combination in 27--31\% for the members and the TESS \gdor stars, close to the 24--27\% expected from coincidences between unrelated frequencies (estimated by pairing $f_1$ with $f_2$ and $f_3$ from random other light curves of the same group). Such relations are more frequent than expected from coincidences for the rotators (38\% against 29\%) and especially the binaries (87\% against 44\%), whose $f_2$ is at $f_1/2$ in 58\% of the light curves; for the binaries this is partly by construction, since a third of them were reclassified for their signal at $f_1/2$. 
The frequency content of the members is thus that of the TESS \gdor stars. Since a single light curve resolves frequencies only to about $1.5/T\approx0.055$\,d$^{-1}$, close modes are often blended, and these numbers are lower limits on the number of modes.
 
Figure~\ref{fig:stacks} shows the TESS and \gaia amplitude spectra of the stars whose frequencies agree, sorted by the \gaia dominant period. Besides the main ridge at the dominant period, the TESS spectra show a fainter secondary ridge at about half that period, as found by \citet{HeyAerts2024} for their g-mode pulsators. It can be due to harmonics of the dominant frequency or to prograde quadrupole ($\ell=2$) modes, which appear at about twice the frequency of the prograde dipole modes \citep{GangLi2020}; the resolution of a single light curve does not allow us to separate the two. In the \gaia spectra this ridge is too weak to be seen, whereas the main ridge has a mirror image at $|4 - f_\mathrm{dom}|$\,d$^{-1}$, an alias from the 6\,h spin period of \gaia.
    
\section{Conclusions}
\label{sec:conclusions}

Most bona fide \gdor stars confirmed with TESS are misclassified as SOLARLIKE or left unclassified by the \gdr4 supervised classification. To recover them, we trained a classifier that uses only \gaia data: the DR4 latent representation, which summarises the \gaia time series and XP and RVS spectra, and the dominant frequency of the $G$ time series. TESS classifications provide the training labels and set the thresholds; the TESS light curves were used to remove binaries and blends from the positive examples and to validate the catalogue.

The classifier separates TESS \gdor stars from all labelled contaminants with an AUC of 0.99 and from rotational variables, the most similar contaminant, with 0.91. The \gaia data therefore contain the information needed to distinguish \gdor stars from the stars of the SOLARLIKE class, and their misclassification in DR4  likely stems from biases in the training set of the DR4 supervised classification \citep{DR4-DPACP-258} rather than from a limitation of the data.


The main catalogue contains 22\,315 \gdor candidates, 16\,928 of which form a high-purity subsample. Of the members, 85\% are not in any of our reference samples. 
Its completeness, estimated from the recall of the TESS \gdor stars, decreases from 83\% at $G<13$ to 57\% at $G=13$--14 and 44\% at $G=14$--15, with upper limits on the purity of 0.92--0.97. It is also lower at low dominant frequencies and above the \gdor locus in the CMD, so that slowly rotating \gdor stars and evolved, luminous ones are under-represented.

The TESS light curves confirm the classification: their dominant frequency agrees with the \gaia one for 82\% of the high-purity members and 79\% of the other members, against 90\% of the TESS \gdor stars, and about half of the members show three independent g-mode frequencies, as many as the TESS \gdor stars. Only 2--3\% of the members show a significant signal at half the dominant frequency, the signature of rotational variables and binaries. For every source in the initial selection, the catalogue provides the classifier score, the membership stability fractions under the latent uncertainties, and a score for being hotter than the selection window, and for the members with TESS light curves the TESS frequencies and flags for possible binaries and blends. The catalogue, code, and notebooks of this analysis are available at \url{https://github.com/IvS-KULeuven/gdor_catalogue_gaia_dr4}.

\begin{acknowledgements} 

PH and CA acknowledge support from the BELgian Federal Science Policy Office (BELSPO) for the provision of financial support in the framework of the PRODEX Programme of the European Space Agency (ESA) under contract number 4000151081. 
PH, MK, DJF, and CA acknowledge funding from the Research Foundation Flanders (FWO) under grant agreement G051626N.
CA and PH acknowledge financial support from the European Research Council (ERC) under the Horizon Europe programme (Synergy Grant agreement N°101071505: 4D-STAR).
While partially funded by the European Union, views and opinions expressed are however those of the author(s) only and do not necessarily reflect those of the European Union or the European Research Council. Neither the European Union nor the granting authority can be held responsible for them.
DJF and CA acknowledges financial support from the Flemish Government under the long-term structural Methusalem funding program by means of the project SOUL: Stellar evOlution in fUll gLory, grant METH/24/012 at KU Leuven. 

This work has made use of data from the European Space Agency (ESA) mission \gaia (\url{https://www.cosmos.esa.int/gaia}), processed by the \gaia Data Processing and Analysis Consortium (DPAC,
\url{https://www.cosmos.esa.int/web/gaia/dpac/consortium}). Funding for the DPAC has been provided by national institutions, in particular the institutions participating in the \gaia Multilateral Agreement. 
This work has made use of the Python package GaiaXPy, developed and maintained by members of the \gaia Data Processing and Analysis Consortium (DPAC) and in particular, Coordination Unit 5 (CU5), and the Data Processing Centre located at the Institute of Astronomy, Cambridge, UK (DPCI). 

\end{acknowledgements}

\bibliographystyle{aa} 
\bibliography{references,dpac,dr4-papers}

\begin{appendix}

\section{Input sample} \label{app:input}

\begin{lstlisting}[caption={ADQL query for the initial selection (Sect.~\ref{sec:selection}). It returns the 141\,121 sources of the initial selection from the parent sample (\texttt{model\_name = 'VADE\_BRIGHT'}). 
Numbered comments correspond to the selection criteria (1)--(7).  The significances $\sigma_{24}$ (\texttt{phot\_g\_scanangle\_sig24}) and $\sigma_{35}$ (\texttt{astro\_scanangle\_sig35}) are null when below 1, so such sources pass criterion (4).}, label={lst:initial_selection}]
SELECT source_id, latent_coordinates, 
phot_g_mean_mag, ls_frequency
FROM gaiadr4.vari_unsupervised
JOIN gaiadr4.vari_classifier_feature 
     USING(source_id)
JOIN gaiadr4.ap_xp USING(source_id)
JOIN gaiadr4.gaia_source USING(source_id)
JOIN gaiadr4.spurious_signal USING(source_id)
WHERE model_name = 'VADE_BRIGHT'
  -- (1) parallax S/N
  AND parallax_over_error > 5
  -- (2) dereddened colour
  AND bp_rp - ebpminrp_gspphot
        BETWEEN 0.22 AND 0.61
  -- (3) absolute magnitude, dereddened
  AND phot_g_mean_mag + 5 * LOG10(parallax) 
      - 10 - ag_gspphot BETWEEN 0.5 AND 3.5 
  -- (4) scan-angle filter
  AND (phot_g_scanangle_sig24 IS NULL 
  OR NOT (phot_g_scanangle_sig24 > 7.984
  OR (phot_g_scanangle_sig24 
        BETWEEN 5.469 AND 7.984
  AND astro_scanangle_sig35 IS NOT NULL 
  AND astro_scanangle_sig35 > 3.715)))
  -- (5) significant periodicity
  AND ls_frequency_fap_log10_g_fov < -3
  -- (6) g-mode frequency band
  AND ls_frequency BETWEEN 0.2 AND 5.0
  -- (7) not at the 4 d^-1 spin harmonic 
  AND NOT (ls_frequency BETWEEN 3.95 AND 4.05)
\end{lstlisting}

\section{The catalogue} \label{app:catalogue}
 
The catalogue contains one row per source of the initial selection (141\,121 sources); Table~\ref{tab:columns} describes its columns. Members of the main catalogue and of the high-purity subsample are marked by \texttt{gdor\_candidate} and \texttt{gdor\_high\_purity}. Negative examples are never members, whatever their score. The TESS columns are given for the sources whose TGLC light curves we analysed (Sect.~\ref{sec:tess}): all members, all TESS-classified stars, and a random subset of the rejected sources. They refer to the light curve with most points, except \texttt{tess\_match} and \texttt{tess\_r\_half}, which summarise all light curves of a star.
 
A TESS pixel (21\arcsec) can include a variable neighbour, which \gaia resolves. We therefore test whether the \gaia $G$ epoch photometry shows a TESS signal at frequency $f$. We take the highest \gaia Lomb--Scargle amplitude $A$ within $1/T$ of $f$, with $T$ the length of the TESS light curve, which allows for the uncertainty of the TESS frequency, and compare it with the highest amplitudes in 12 control windows at 0.71--1.29 times $f$ through $z=(A-\tilde{A})/\sigma$, where $\tilde{A}$ is the median of the control amplitudes and $\sigma$ is 1.4826 times their median absolute deviation. 
The signal is absent from the \gaia photometry when $z<3$, although a signal with half the TESS amplitude would have given $z\geq5$. A star is flagged as a possible blend (\texttt{tess\_flag\_blend}) when the signal is absent at $f_1$, for stars whose $f_1$ differs from $f_\mathrm{dom}$ in most of their light curves (tested in the light curve of this kind with the highest S/N of $f_1$), or at $f_\mathrm{dom}/2$, for stars with a significant signal at $f_1/2$ (tested in the light curve with the strongest signal at $f_1/2$ among those in which $f_1$ agrees with $f_\mathrm{dom}$), or when such a star has no light curve in which $f_1$ agrees with $f_\mathrm{dom}$. This applies to 1.7\% of the high-purity members and 4.0\% of the other members, against 0.8\% of the TESS \gdor stars.
 
A star is flagged as a possible binary (\texttt{tess\_flag\_binary}) when it has a significant signal at $f_1/2$ (S/N $\geq4$ and $A(f_1/2)/A(f_1)\geq0.1$, medians over its light curves) and is not flagged as a possible blend. Rotational variables with two spot groups also produce this signal. Conversely, the flag can miss binaries whose dominant TESS signal is pulsation and whose orbital signal is weak at $f_1/2$. 
A significant signal at $f_1/2$ is found in 2.0\% of the high-purity members and 3.1\% of the other members, against 22\% of a random sample of rejected sources; without the possible blends, 1.5\%, 2.0\%, and 20\% are flagged. 
Among the TESS \gdor stars the fraction is nearly zero by construction, since such stars were reclassified as binaries (Sect.~\ref{sec:labels}).

\begin{figure*}
  \centering
  \includegraphics[width=0.85\textwidth]{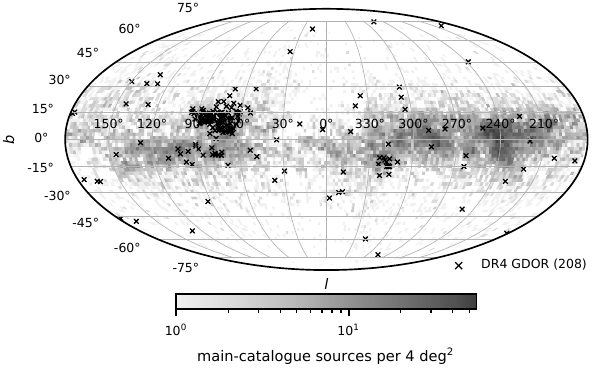}
  \caption{Sky distribution of the main catalogue in Galactic coordinates (grey, sources per 4\,deg$^2$), with the
  sources classified as GDOR in DR4 (black crosses), which concentrate in the \textit{Kepler} field ($l\approx76\degr$, $b\approx13\degr$).}
  \label{fig:sky}
\end{figure*}

\begin{table*}
  \caption{Columns of the catalogue.}
  \label{tab:columns}
  \centering
  \small
  \begin{tabular}{lp{0.72\textwidth}}
    \hline\hline
    Column & Description \\
    \hline
    \texttt{source\_id} & \gdr4 source identifier \\
    \texttt{dr3\_source\_id} & \gaia DR3 identifier of the probable counterpart \\
    \texttt{score} & Out-of-fold classifier score \\
    \texttt{score\_std} & Standard deviation of the score over 100 realisations of the latent variables (Appendix~\ref{app:stability}) \\
    \texttt{threshold\_main}, \texttt{threshold\_high} & Score thresholds of the main catalogue and the high-purity subsample in the $G$ bin of the source \\
    \texttt{gdor\_candidate} & Member of the main catalogue \\
    \texttt{gdor\_high\_purity} & Member of the high-purity subsample \\
    \texttt{p\_main}, \texttt{p\_high} & Fraction of the realisations in which the source passes the main and high-purity thresholds (Appendix~\ref{app:stability}) \\
    \texttt{label\_src} & Training label (Sect.~\ref{sec:labels}): \texttt{pos\_tess} (TESS \gdor star); \texttt{neg\_ROT\_tess}, \texttt{neg\_BIN\_tess}, \texttt{neg\_BINvet\_tess}, \texttt{neg\_SPB\_tess}, \texttt{neg\_DSCT\_tess} (TESS rotational variable, binary of \citealt{HeyAerts2024}, reclassified binary, SPB star, $\delta$~Sct star); \texttt{neg\_}\textit{class} (DR4 class with probability $>0.95$); \texttt{heldout\_xmatch} (cross-match \gdor star); \texttt{unlabeled} \\
    \texttt{bp\_rp0}, \texttt{M\_G0} & $(G_\mathrm{BP}-G_\mathrm{RP})_0$ and $M_{G,0}$, dereddened with GSP-Phot \\
    \texttt{bp\_rp0\_esphs} & $(G_\mathrm{BP}-G_\mathrm{RP})_0$ dereddened with ESP-HS, if available \\
    \texttt{p\_hot} & Probability that the ESP-HS colour is bluer than the selection window (Sect.~\ref{sec:hot}) \\
    \texttt{ls\_frequency} & Dominant frequency $f_\mathrm{dom}$ of the $G$ field-of-view time series [d$^{-1}$] \\
    \texttt{classifier\_best\_class\_name} & \gaia DR4 supervised class \\
    \texttt{in\_aerts2025}, \texttt{in\_heyaerts2024} & In the samples of \citet{Aerts2025} and \citet{HeyAerts2024} \\
    \texttt{heyaerts2024\_class} & Class assigned by \citet{HeyAerts2024} \\
    \texttt{xmatch\_cat} & Catalogue of the cross-match \gdor stars \\
    \texttt{tess\_n\_sectors} & Number of TESS light curves analysed \\
    \texttt{tess\_match} & Most common outcome of the comparison of $f_\mathrm{dom}$ with the TESS frequencies (Sect.~\ref{sec:tess}) \\
    \texttt{tess\_sector} & TESS sector of the light curve with most points \\
    \texttt{tess\_f1}, \texttt{tess\_f2}, \texttt{tess\_f3} & Prewhitened TESS frequencies of that light curve [d$^{-1}$] \\
    \texttt{tess\_snr1}, \texttt{tess\_snr2}, \texttt{tess\_snr3} & Their S/N \\
    \texttt{tess\_r\_half} & $A(f_1/2)/A(f_1)$, median over the light curves \\
    \texttt{tess\_flag\_binary} & Possible binary \\
    \texttt{tess\_flag\_blend} & Possible blend \\
    \hline
  \end{tabular}
\end{table*}

\section{Features} \label{app:features}

\begin{figure}
  \centering
  \includegraphics[width=\hsize]{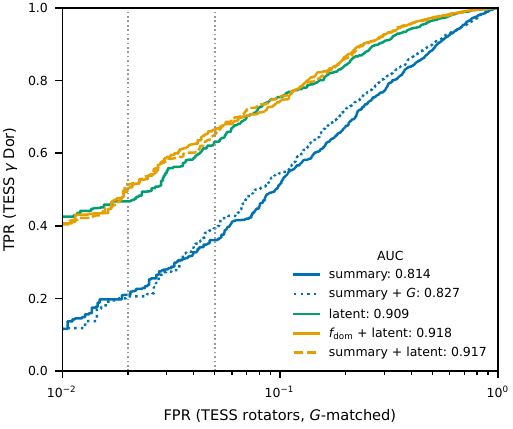}
  \caption{ROC curves of classifiers trained on different feature sets, for the TESS \gdor stars against the TESS rotational variables weighted to the $G$ distribution of the former. The legend gives the AUC. Dotted lines: false-positive rates of the high-purity (2\%) and main (5\%) thresholds.}
  \label{fig:features}
\end{figure}

To see where the separation comes from, we trained the classifier of Sect.~\ref{sec:training} on other feature sets, with the same labels, weights, and folds. The summary set contains eight quantities that a classification without the latent representation would use: the dereddened colour, $f_\mathrm{dom}$ and its FAP, the amplitude of the $G$ variability relative to the noise floor at the same magnitude, the scan-angle significances $\sigma_{24}$ and $\sigma_{35}$, the correlation of the $G$ photometry with the BP/RP flux excess factor, and the RUWE. Figure~\ref{fig:features} compares the resulting ROC curves for the TESS \gdor stars against the TESS rotational variables.
Here the rotators are weighted to the $G$ distribution of the TESS \gdor stars and a single threshold is used for all magnitudes, so the values for the final feature set differ slightly from the unweighted AUC (0.91) and the recall with per-bin thresholds (0.64) of Sect.~\ref{sec:catalogue}.
 
The summary features reach an AUC of 0.81 and recover 36\% of the TESS \gdor stars at the 5\% false-positive rate of the main catalogue, against 0.91 and 63\% for the latent features alone. Adding $G$ to the summary features changes little (0.83 and 39\%), as expected after the magnitude reweighting of the negatives. Adding $f_\mathrm{dom}$ to the latent features raises the recovery to 66\% (AUC 0.92), and adding all the summary features gives the same result (0.92 and 65\%), so that $f_\mathrm{dom}$ is the only summary feature that adds information to the latent features. The latent features also separate the TESS \gdor stars from the SPB stars better than the summary features (AUC 0.97 against 0.89).
 
\section{Membership stability} \label{app:stability}

The latent variables come with $1\sigma$ uncertainties \citep{DR4-DPACP-298}. To propagate them, we draw 100 realisations of each source's latents from independent Gaussian distributions centred on the measured values, with these uncertainties as standard deviations. We then recompute the scores with the trained models and re-derive the thresholds for each realisation. The fractions of realisations in which a source passes the main and high-purity thresholds are given as $p_\mathrm{main}$ and $p_\mathrm{high}$. We call a membership unstable if this fraction is below 0.5, that is, if the source fails the threshold in most realisations.
 
High-purity members are robust: 4.3\% of them have $p_\mathrm{main}<0.5$. Their membership of the high-purity subsample itself is less secure: 25\% of them have $p_\mathrm{high}<0.5$, although nearly all remain in the main catalogue. Members of the main catalogue outside the high-purity subsample lie closer to the threshold, and 53\% of them are unstable. In total, 16\% of the main catalogue is unstable, while only 466 (0.5\%) of the 90\,617 non-members that are not negative examples pass the threshold in most realisations.
 
Since the perturbations add noise to latents that are already noisy, the scores decrease on average, and these fractions are upper limits on the effect of the latent uncertainties. $p_\mathrm{main}$ is therefore best read as a measure of how secure a membership is, rather than as a calibrated probability. The 18\,733 members with $p_\mathrm{main}\ge0.5$ form a subsample whose membership is stable within the latent uncertainties.

\section{TESS light curves}
\label{app:tess}
 
We used the TGLC aperture flux. The calibrated TGLC aperture flux is detrended with a biweight filter with a 1\,d window \citep{Han_2023}, which introduces systematic signals at 0.9--1\,d$^{-1}$ \citep{lops2catalogue} and suppresses variability on timescales of a day or longer. For sinusoids sampled as a TESS sector, the filter \citep[implemented in \texttt{wotan};][]{wotan} keeps only 24\% of the amplitude at 0.5\,d$^{-1}$ and distorts it by up to 26\% at higher frequencies.
We kept the cadences with \texttt{TESS\_flags} $=0$ and \texttt{TGLC\_flags} $=0$ and split each light curve into segments at gaps longer than 0.5\,d, which separates the two orbits of a sector. In each segment we fitted the flux with a linear function of time plus the background flux $b$ and $b^2$, which model the scattered light, iterating three times with 4$\sigma$ clipping so that eclipses and outliers do not drive the fit, and expressed the residuals in parts per thousand (ppt) of the median flux. We dropped segments shorter than 1\,d, clipped points more than 5$\sigma$ (robust standard deviation) above the median, which removes scattered-light flashes while keeping eclipses, and discarded sectors with fewer than 100 points or a non-positive median flux (over-subtracted background).
 
For each light curve we computed the Lomb--Scargle amplitude spectrum from 0.02\,d$^{-1}$ to 24\,d$^{-1}$ or 0.98 times the Nyquist frequency, whichever is lower, oversampled ten times relative to the resolution $1/T$. We extracted three frequencies above 0.2\,d$^{-1}$ by iterative prewhitening. At each step the candidate is the highest-amplitude peak among those with S/N $\geq 4$ (or the peak with the highest S/N if none reaches 4), which keeps red noise at low frequency from being selected; peaks within $1.5/T$ of a frequency already extracted are excluded. After each step all frequencies, amplitudes and phases are refined together by non-linear least squares. The noise level is a running median of the amplitude spectrum, with a half-width of 1\,d$^{-1}$ that narrows to $0.4f$ at low frequency to follow the rise of red noise. The final S/N of each frequency is its amplitude divided by this noise level, computed from the spectrum of the residuals after prewhitening all three frequencies. The amplitude at a given frequency, such as $f_\mathrm{dom}$ or $f_1/2$, is that of a sinusoid at that fixed frequency fitted together with the prewhitened frequencies, excluding those within $0.5/T$ of it.

\begin{figure*}
  \centering
  \includegraphics[width=\textwidth]{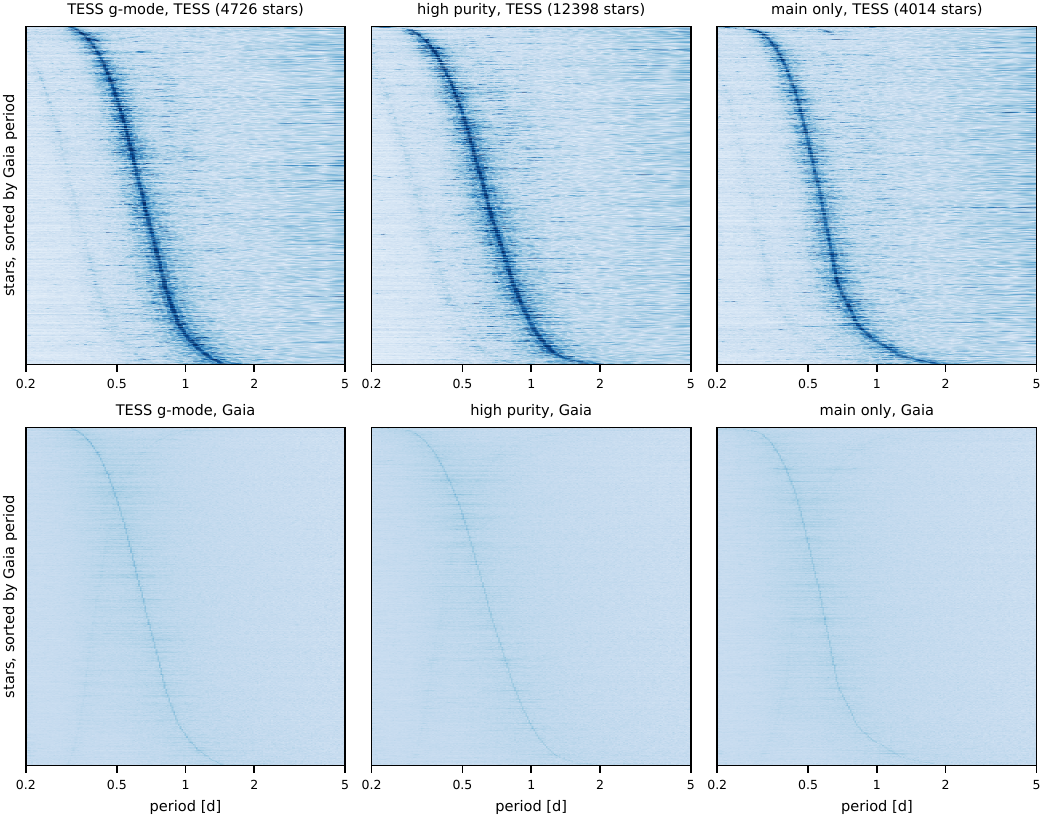}
  \caption{TESS (top) and \gaia $G$ (bottom) amplitude spectra against period of the TESS \gdor stars, high-purity members, and other members of the main catalogue, one row per star, divided by its median and sorted by the \gaia dominant period, from the shortest (top) to the longest (bottom). Only stars whose TESS $f_1$, $f_2$, or $f_3$ agrees with $f_\mathrm{dom}$ in at least one light curve and that are not flagged as possible blends are shown, with the light curve that has most points among these. The \gaia spectra are weighted by the epoch uncertainties. 
  The fainter ridge at about half the dominant period in the TESS spectra comes from harmonics or prograde quadrupole modes (Sect.~\ref{sec:tess}). The mirror image of the main ridge about 0.5\,d in the \gaia spectra is an alias of the 6\,h spin period of \gaia.
  }
  \label{fig:stacks}
\end{figure*}

\begin{figure*}
  \centering
  \includegraphics[width=\textwidth]{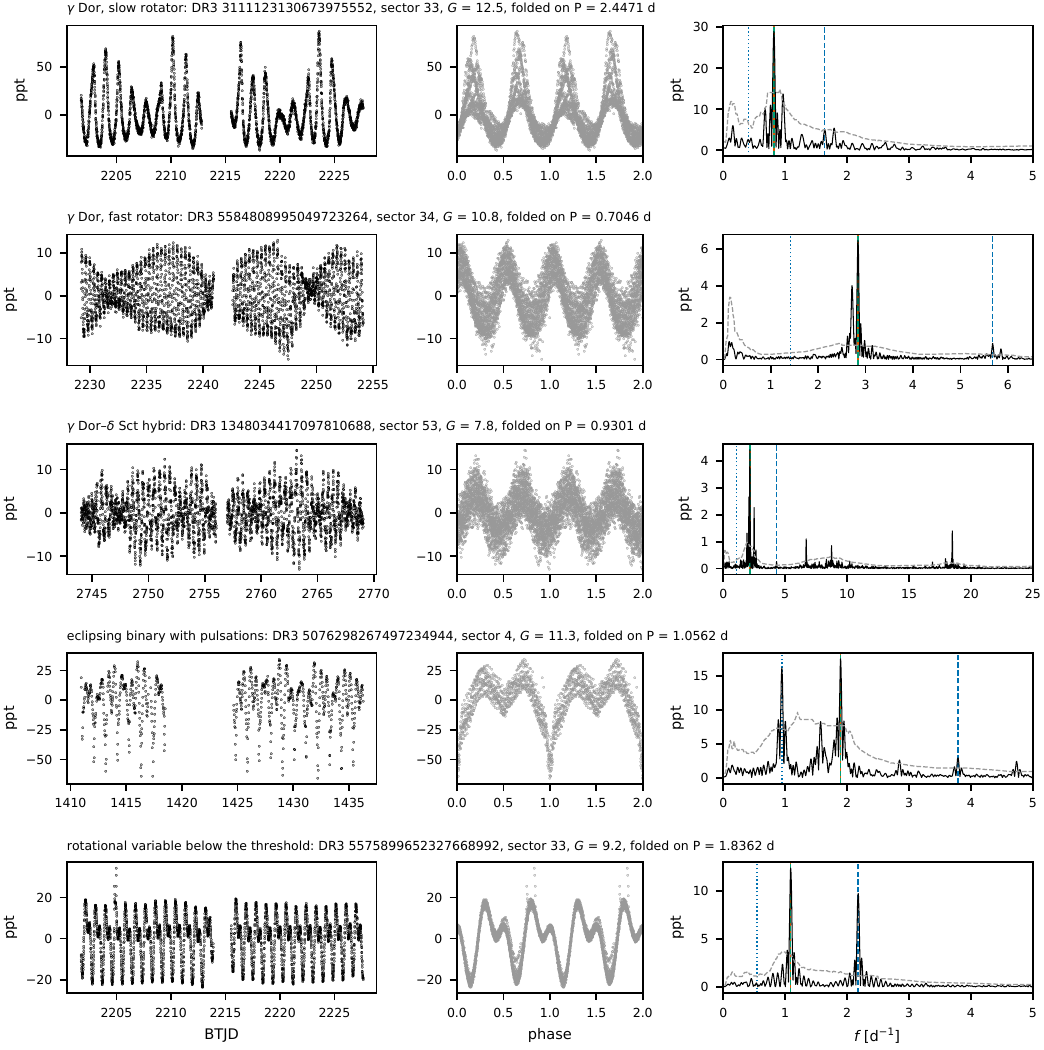}
  \caption{TESS light curves of four members of the main catalogue and of a rotational variable just below its threshold, one row per star, for the light curve with most points. Left: light curve. Middle: light curve folded on twice the period of the dominant TESS frequency $f_1$. Right: amplitude spectrum, with the S/N $=4$ level (grey dashed line), $f_1$ (orange solid line), $f_1/2$ and $2f_1$ (blue dotted and dashed lines), and the \gaia dominant frequency $f_\mathrm{dom}$ (green dashed line). Top to bottom: \gdor stars with a low and a high dominant frequency, which for prograde dipole modes indicate slow and fast near-core rotation \citep{Aerts2025-frot}; a \gdor--$\delta$~Sct hybrid, in a light curve with 10-min cadence, so that its p~modes are not reflections above the Nyquist frequency; an eclipsing binary with pulsations, flagged as a possible binary, whose eclipses are also seen in the \gaia photometry and whose \gaia dominant frequency is an orbital harmonic; and a rotational variable just below the threshold of the main catalogue, whose light curve is consistent with two spots of different size at different longitudes.} 
  \label{fig:tglc_lc}
\end{figure*}

\end{appendix}

\end{document}